\documentclass[sigconf]{aamas}

\usepackage{balance} 
\usepackage{subfiles}

\newcommand{\exampleend}{\unskip\nobreak\hfill\ensuremath{\blacksquare}}

\makeatletter
\gdef\@copyrightpermission{
  \begin{minipage}{0.2\columnwidth}
   \href{https://creativecommons.org/licenses/by/4.0/}{\includegraphics[width=0.90\textwidth]{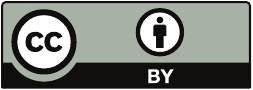}}
  \end{minipage}\hfill
  \begin{minipage}{0.8\columnwidth}
   \href{https://creativecommons.org/licenses/by/4.0/}{This work is licensed under a Creative Commons Attribution International 4.0 License.}
  \end{minipage}
  \vspace{5pt}
}
\makeatother

\setcopyright{ifaamas}
\acmConference[AAMAS 2027]{Proc.\@ of the 26th International Conference
on Autonomous Agents and Multiagent Systems (AAMAS 2027)}{3--7 May 2027}{Hanoi, Vietnam}{M.~Baldoni, F.~Fang, W.~Yeoh, N.~Yorke-Smith (eds.)}
\copyrightyear{2027}
\acmYear{2027}
\acmDOI{}
\acmISBN{}

\submissionType{Research Paper Track}

\title[Robust Network Coordination]{Robust Network Coordination through Information: Feasibility, Optimality, and Computation}

\author{Farzaneh Farhadi}
\affiliation{
  \institution{Aston University}
  \city{Birmingham}
  \country{United Kingdom}}
\email{f.farhadi@aston.ac.uk}

\author{Maria Chli}
\affiliation{
  \institution{Aston University}
  \city{Birmingham}
  \country{United Kingdom}}
\email{m.chli@aston.ac.uk}

\begin{abstract}
Information design can coordinate autonomous agents by changing their beliefs,
but recommendations become fragile when strategic complementarities create
multiple equilibria. We study an informed designer who privately recommends
binary actions to agents who interact on an undirected weighted network with
nonnegative symmetric complementarities, assuming that they conservatively
select the smallest equilibrium. Moving from global to local interactions
raises two questions: when do all-or-none policies remain optimal, and when
they are insufficient, can an optimal targeted policy be computed efficiently?

Under homogeneous intrinsic returns, we identify \emph{balancedness}, meaning
that no induced subnetwork is more interaction-dense than the full network, as
the sharp boundary for prior-independent all-or-none optimality. Balanced
networks never require partial targeting; when balancedness fails, targeting
can outperform all-or-none policies by an arbitrarily large factor. For a
fixed prior, an exact cut condition determines whether full adoption is
achievable and identifies the network bottleneck. When partial targeting must
be considered, we compress the factorial sequential-order formulation into an
exact linear programme with $O(|\Theta|(|V|+|E|))$ variables and constraints;
an optimum uses at most $n+1$ nested adopter sets per state. Experiments
illustrate the balancedness boundary, demonstrate scalability to sparse
networks with $500$ agents, and reveal a positive but heterogeneous
association between imbalance and targeting gain. Thus network structure
provides both a diagnostic for when targeting matters and a computational
route to optimal robust coordination.
\end{abstract}


\newcommand{\BibTeX}{\rm B\kern-.05em{\sc i\kern-.025em b}\kern-.08em\TeX}

\begin{document}




\maketitle

\section{Introduction}
\label{sec:introduction}

Many multi-agent systems require decentralised agents to coordinate under incomplete information. Platforms, regulators, and network operators
may possess information unavailable to individual agents and use private
recommendations, rather than payments or mandates, to guide their decisions.
Information design studies how such recommendations shape collective
behaviour by changing beliefs while leaving actions and payoffs
unchanged~\cite{Kamenica2011,BergemannMorris2016}.

For instance, a local authority may know more than fleet operators about
future charging provision, incentives, or electric-vehicle demand. It can use
targeted recommendations to convey this decision-relevant information and
encourage informed adoption. Similar informational asymmetries arise in
compatible technologies, cybersecurity standards, digital public
infrastructure, and shared protocols.

The EV setting also exhibits local complementarities: an operator's return
rises when connected operators adopt, owing to shared infrastructure and
interoperability. This makes recommendations fragile: a recommendation profile may be obedient, with each agent willing to comply if others do, yet coexist with a less cooperative equilibrium. Standard approaches verify that the recommended profile is an equilibrium, but not that agents select it. Conservative agents
may instead select the smallest equilibrium, causing coordination to collapse
\cite{Morris2000,Watts2002}. Robust implementation addresses this through sequential obedience: adoption must be profitable without relying on neighbours whose own adoption remains uncertain~\cite{MorrisOyamaTakahashi2024}.

We study an informed designer who observes a state and privately recommends
whether agents interacting on an undirected network with nonnegative symmetric
complementarities should adopt. Agents conservatively select the smallest
equilibrium. With global complementarities, optimal robust policies take a
simple all-or-none form, recommending adoption to either all agents or none
\cite{FarhadiChli2026}. Local network interactions fundamentally change the
problem: agents draw support from different sets of neighbours, allowing a
dense subgroup to sustain robust adoption even when network-wide adoption
fails. For example, a cohesive group of connected fleet operators may
electrify while more weakly connected operators remain inactive. This raises
two questions. Which network structures preserve the all-or-none optimality
of the global-complementarity model? When partial adoption matters, can an
optimal robust coordination policy be computed efficiently at scale?

\paragraph{Contributions.} We provide three main results.

\begin{enumerate}
    \item \textbf{A sharp network diagnostic.}
    We introduce \emph{balancedness}: no induced subgroup has greater interaction weight per agent than the full network. Under homogeneous
    intrinsic returns, statewise balancedness guarantees that every feasible robust
    policy can be replaced, without loss, by one using only full adoption and
    no adoption. For state-independent weights, we prove the prior-independent
    converse: on an unbalanced network, the best all-or-none policy can be
    arbitrarily worse than the unrestricted optimum. Because balancedness is
    polynomially testable, it diagnoses whether subgroup targeting can be
    discarded for a specified or estimated interaction network.

    \item \textbf{A prior-specific full-adoption diagnostic.}
    In the same homogeneous-return setting, we derive an exact cut condition
    for robust full adoption under a specified prior. Its minimising set is the network bottleneck, receiving the least prior-expected support per member. Thus an unbalanced network may permit valuable partial
    coordination while still supporting full adoption under a favourable
    prior.

      \item \textbf{Exact polynomial-time optimisation.}
   When partial coordination is needed, the direct robust-policy formulation
    has factorial size. We compress it exactly into a linear programme with
    $O(|\Theta|(|V|+|E|))$ variables and constraints for arbitrary
    agent-specific returns and node-additive objectives on undirected networks
    with nonnegative symmetric, possibly state-dependent weights. An implementable optimal policy can be reconstructed using at most $n+1$ nested terminal adopter sets per state.
\end{enumerate}

The results have complementary scopes. The sharp
balancedness and prior-specific characterisations use homogeneous returns,
whereas exact compression permits agent-specific returns but requires
nonnegative symmetric interactions and node-additive objectives.
Asymmetric interactions, negative externalities, and
non-node-additive objectives remain natural extensions.

We complement these theoretical results with experiments that confirm the
predicted balancedness boundary, demonstrate scalability to sparse networks
with $500$ agents, and test whether greater imbalance predicts larger gains
from partial targeting. Across 150 instances from three network families,
greater imbalance is positively associated with targeting gain, although the
strength of this relationship varies across families.


\section{Related Work and Positioning}
\label{sec:related-work}

\paragraph{Information design in multi-agent systems.}
Bayesian persuasion studies how an informed sender influences a receiver
through information disclosure~\cite{Kamenica2011}. Information design and
Bayes correlated equilibrium extend this perspective to strategic
multi-agent environments~\cite{BergemannMorris2016}, while multi-receiver
models study private recommendations and correlated actions
\cite{ArieliBabichenko2019}. The algorithmic literature asks when optimal
signalling policies can be computed efficiently or approximated
\cite{Dughmi2017,DughmiXu2019}, including in succinctly represented games
with payoff externalities~\cite{ZhouNguyenXu2022}. Our paper contributes to
this literature by combining private recommendations, local positive
externalities, and conservative equilibrium selection. The challenge is not
only to make the recommended profile obedient, but also to ensure that it
survives agents' uncertainty about their neighbours' participation.

\paragraph{Robust implementation and the global-to-local transition.}
Information design under alternative or adverse outcome-selection rules is
studied in~\cite{MathevetPeregoTaneva2020,InostrozaPavan2023}. Our
equilibrium-selection foundation builds on the sequential-obedience
characterisation of smallest-equilibrium implementation in binary-action
supermodular games~\cite{MorrisOyamaTakahashi2024}. When complementarities
are global, so payoffs depend only on aggregate adoption, this framework
yields an all-or-none optimal policy and a threshold determining when to
recommend full rather than no adoption~\cite{FarhadiChli2026}. We extend this
analysis to local, network-dependent complementarities, where agent identity
and network structure determine whether all-or-none recommendations remain
sufficient and how an optimal targeted policy can be computed otherwise.

\paragraph{Coordination and information on networks.}
Network games study how local interactions shape strategic behaviour and
equilibrium outcomes~\cite{Galeotti2010,BramoulleKrantonDamours2014}, while
contagion and influence models examine how adoption spreads through network
structure~\cite{JacksonYariv2007,Morris2000,Watts2002,
KempeKleinbergTardos2003}. Related intervention models seed selected agents
or change their incentives~\cite{GaleottiGolubGoyal2020}. Our designer does
neither: information is the only intervention, and recommendations must
remain effective when agents reason conservatively about others' compliance.
Within network information design, \cite{EgorovSonin2020} study access to and
transmission of information, while \cite{Candogan2022} studies public
persuasion in binary-action network games and connects optimal signals to
graph cores. We instead allow private recommendations, require robustness to
smallest-equilibrium selection, and optimise the recommendation policy
rather than fixing a public signal, posterior, or target group. Our use of a
network potential builds on the theory of potential games
\cite{MondererShapley1996}, while balancedness turns that potential into a
computable diagnostic of when network-aware targeting can matter.

\paragraph{Organisation.}
Section~\ref{sec:model} introduces the network game and robust-policy
formulation. Section~\ref{sec:balancedness} establishes the sharp
balancedness results and a prior-specific full-adoption diagnostic.
Section~\ref{sec:computation} develops the exact compression and
polynomial-size formulation, followed by the computational evaluation and
conclusion.


\section{Model and Robust Implementation}
\label{sec:model}

We extend robust information design from global complementarities, where only
aggregate adoption matters, to local interactions on a network. The key
difference is that an agent's incentive now depends on \emph{which} other
agents adopt. We first define the network game and then formulate robust
private recommendations under conservative equilibrium selection.

\begin{figure*}[ht]
    \centering
    \includegraphics[width=0.95\textwidth]
    {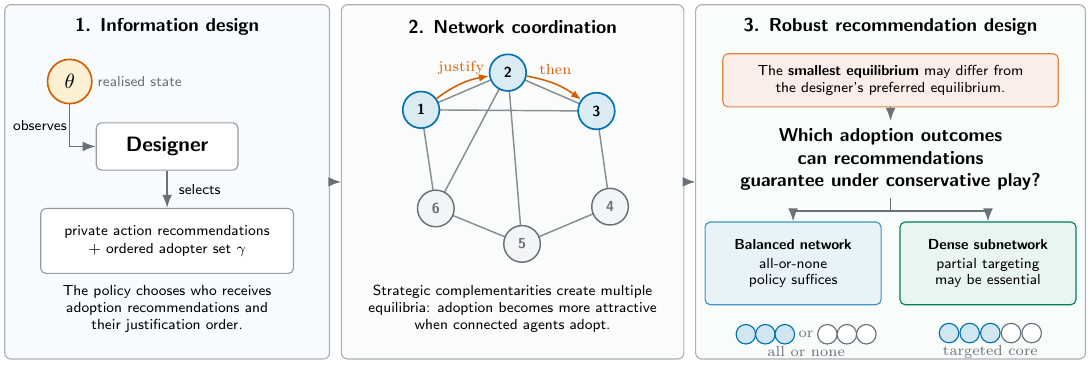}
    \caption{Robust information design on networks. After observing the state, the
designer sends private recommendations that support progressive adoption.
Under strategic complementarities and smallest-equilibrium selection, network
structure determines whether all-or-none coordination suffices or targeting a
dense subnetwork is valuable.}
    \label{fig:problem-overview}
\end{figure*}

\subsection{Network coordination game}
\label{subsec:network-game}

There is a finite set of agents $V=\{1,\ldots,n\}$ and a finite state space
$\Theta$. The state $\theta\in\Theta$ is drawn from a full-support prior
$\mu\in\Delta(\Theta)$. A designer observes $\theta$, whereas the agents do
not. Each agent $i\in V$ chooses a binary action $a_i\in\{0,1\}$, interpreted
as non-adoption and adoption, respectively. For an action profile $a$, let
\[
 S(a):=\{i\in V:a_i=1\}
\]
denote its adopter set.

Agents interact on a fixed undirected graph $G=(V,E)$. The neighbourhood of
$i$ is $N(i)=\{j\in V:\{i,j\}\in E\}$. An edge $\{i,j\}\in E$ has a
nonnegative symmetric weight
$w_{ij}(\theta)=w_{ji}(\theta)\geq0$, measuring the strength of the
complementarity between $i$ and $j$ in state $\theta$; we set
$w_{ij}(\theta)=0$ for $\{i,j\}\notin E$. Agent $i$'s utility is
\begin{equation}
 u_i(a,\theta)
 =
 a_i\left(
 b_i(\theta)-c_i+
 \sum_{j\in N(i)}w_{ij}(\theta)a_j
 \right),
 \label{eq:utility}
\end{equation}
where $b_i(\theta)$ is the stand-alone benefit of adoption and $c_i$ is its
cost. The summation captures the additional benefit generated by adopting
neighbours. Thus stronger or more numerous adopting neighbours make adoption
more attractive.

Let $q_i(\theta):=b_i(\theta)-c_i$ denote the intrinsic net return. Given a
set $T\subseteq V\setminus\{i\}$ of other adopters, the incremental payoff
from adoption is
\begin{equation}
 d_i(T,\theta)
 :=
 q_i(\theta)+
 \sum_{j\in N(i)\cap T}w_{ij}(\theta).
 \label{eq:incremental-utility}
\end{equation}
Because the edge weights are nonnegative, $T\subseteq T'$ implies
$d_i(T,\theta)\leq d_i(T',\theta)$. This increasing-differences property is
strategic complementarity in our binary-action setting.

\paragraph{\textbf{EV coordination example.}}
Consider three fleet operators $A,B,C$ located along a transport corridor,
with links $A$--$B$ and $B$--$C$. Their interaction weights are $w_{AB}=3, w_{BC}=1$, so adoption by $A$ and $B$ generates stronger mutual benefits than adoption
across the $B$--$C$ link. The local authority observes whether future charging
conditions involve substantial provision, $H$, or limited provision, $L$,
where $\mu(H)=0.1, \mu(L)=0.9$. Intrinsic returns are homogeneous within each state: $q_i(H)=1, q_i(L)=-1.4$, for $i\in\{A,B,C\}$.
Thus operators differ only through their network positions. In state $L$,
for example, operator $B$ prefers adoption when $A$ adopts, since
$d_B(\{A\},L)=-1.4+3=1.6$, but not when only $C$ adopts, since
$d_B(\{C\},L)=-1.4+1=-0.4$. The identity of the adopting neighbour therefore
matters, unlike under global complementarities.\exampleend

\vspace{5pt}
Symmetric weights make the complete-information game an exact potential
game. For $S\subseteq V$, define
\[
 E[S]:=\{\{i,j\}\in E:i,j\in S\},
 \qquad
 W_\theta(S):=\sum_{\{i,j\}\in E[S]}w_{ij}(\theta),
\]
and potential function
\begin{equation}
 \Phi_\theta(S)
 :=
 \sum_{i\in S}q_i(\theta)+W_\theta(S).
 \label{eq:potential}
\end{equation}
For every $i\notin S$,
$\Phi_\theta(S\cup\{i\})-\Phi_\theta(S)=d_i(S,\theta)$.

The designer evaluates an outcome $(S,\theta)$ through $v(S,\theta)$. Our
structural results use the normalised adoption objective
\begin{equation}
 v(S,\theta)=\frac{|S|}{n}.
 \label{eq:designer-adoption-objective}
\end{equation}
Thus the designer maximises expected adoption; Section~\ref{sec:computation}
extends the computational results to any node-additive objective, including
weighted adoption and state-dependent additive welfare.

\subsection{Sequential information policies}
\label{subsec:hidden-orders}

After observing $\theta$, the designer draws a profile of private messages and
sends each agent its message. By the direct-recommendation principle, any outcome achievable with arbitrary private messages can also be achieved by directly recommending actions~\cite{BergemannMorris2016}.

Direct recommendations do not resolve equilibrium multiplicity. Standard
approaches treat a recommended profile as implementable whenever it is an
equilibrium, effectively allowing the designer to select it when other
equilibria coexist. This is optimistic when agents are unwilling to rely on
others choosing the same favourable outcome. We instead assume that play
settles on the smallest, or least-adoption, equilibrium, whose existence is
guaranteed by strategic complementarities \cite{MorrisOyamaTakahashi2024}.

Under this benchmark, adoption cannot rely circularly on the assumption that
all recommended adopters comply. Instead, the recommendations must admit a
progressive justification from the no-adoption profile. Following the
smallest-equilibrium characterisation of
\cite{MorrisOyamaTakahashi2024}, we represent this requirement by a sequential policy.

Let $\Gamma$ be the set of all ordered subsets of $V$. An element
$\gamma=(i_1,\ldots,i_k)\in\Gamma$ specifies the adopter set
$S(\gamma):=\{i_1,\ldots,i_k\}$ and an order for assessing whether its members
can adopt progressively; agents outside $S(\gamma)$ are recommended no
adoption ($a=0$).

For $i=i_r\in S(\gamma)$, define
its predecessor set $P_i(\gamma):=\{i_1,\ldots,i_{r-1}\}$.
When assessing $i$'s recommendation, only predecessors can be treated as
secure adopters; agents appearing later cannot support agent $i$'s decision.
Therefore, for a fixed state and order, the relevant adoption gain is the
incremental payoff when only predecessors adopt,
$d_i(P_i(\gamma),\theta)$. If these gains are nonnegative along the order,
adoption can build progressively to $S(\gamma)$.

\paragraph{\textbf{EV example revisited: robust full-adoption.}} In the EV example, the order $\gamma=(A,B,C)$ supports full adoption in state
$H$:
\[
 d_A(\varnothing,H)=1,\qquad
 d_B(\{A\},H)=4,\qquad
 d_C(\{A,B\},H)=2.
\]
Operator $A$ adopts without network support, after which its adoption supports
$B$, whose adoption then supports $C$.\exampleend

A sequential policy specifies, for each state, a distribution over ordered
adopter sets: $\pi=(\pi(\gamma\mid\theta))_{\gamma,\theta}$, where
$\pi(\cdot\mid\theta)\in\Delta(\Gamma)$. We use the joint variables
\begin{equation}
 x_{\gamma\theta}
 :=
 \mu(\theta)\pi(\gamma\mid\theta),
 \label{eq:joint-policy}
\end{equation}
where $x_{\gamma\theta}$ is the probability that the state is $\theta$ and
the designer selects recommendation order $\gamma$. Feasibility requires
\begin{equation}
 x_{\gamma\theta}\geq0,
 \qquad
 \sum_{\gamma\in\Gamma}x_{\gamma\theta}=\mu(\theta)
 \quad(\theta\in\Theta).
 \tag{F}\label{eq:feasibility}
\end{equation}

\subsection{Robust optimisation}
\label{subsec:sequential-obedience}

Under standard obedience, an adopter evaluates its recommendation using the
complete set $S(\gamma)\setminus\{i\}$ of other recommended adopters.
Sequential obedience instead requires agent $i$ to rely only on neighbours
preceding it in the policy. Hence, for every $i\in V$,
\begin{equation}
 \sum_{\theta\in\Theta}
 \sum_{\gamma:i\in S(\gamma)}
 x_{\gamma\theta}
 \left[
 q_i(\theta)+
 \sum_{j\in N(i)\cap P_i(\gamma)}w_{ij}(\theta)
 \right]
 \geq0.
 \tag{SO--1}\label{con:so1}
\end{equation}
Because recommendation orders are unobserved, (SO--1) requires adoption to be
profitable in expectation conditional on an adoption recommendation, averaging
over compatible states and orders while using only predecessor support. It is
stronger than standard obedience because
$P_i(\gamma)\subseteq S(\gamma)\setminus\{i\}$.

Agents recommended zero must also prefer not to adopt after all members of
$S(\gamma)$ adopt. Therefore,
\begin{equation}
 \sum_{\theta\in\Theta}
 \sum_{\gamma:i\notin S(\gamma)}
 x_{\gamma\theta}
 \left[
 q_i(\theta)+
 \sum_{j\in N(i)\cap S(\gamma)}w_{ij}(\theta)
 \right]
 \leq0
 \qquad(i\in V).
 \tag{SO--0}\label{con:so0}
\end{equation}
Together, (SO--1) and (SO--0) ensure that adoption can progress to the intended
set but cannot expand beyond it.

The designer's robust information-design problem is therefore
\begin{equation}
\begin{aligned}
 \max_x\quad&
 \sum_{\theta\in\Theta}\sum_{\gamma\in\Gamma}
 x_{\gamma\theta}v(S(\gamma),\theta)\\
 \text{s.t.}\quad&
 \eqref{eq:feasibility},\
 \eqref{con:so1},\
 \eqref{con:so0}.
\end{aligned}
\tag{H--LP}\label{lp:hidden-order}
\end{equation}
The formulation is linear, but it contains one variable for every state and
ordered subset:
\begin{equation}
 |\Theta||\Gamma|
 =
 |\Theta|\sum_{k=0}^{n}\frac{n!}{(n-k)!}.
 \label{eq:hidden-order-count}
\end{equation}
This factorial representation motivates the exact compression developed in
Section~\ref{sec:computation}.

\paragraph{\textbf{EV example revisited: robust partial adoption.}} Let us examine how (SO--1) and (SO--0) operate in the EV network. In state $L$, suppose the designer targets $S=\{A,B\}$ and assigns equal
probability to the orders $(A,B)$ and $(B,A)$. Because the order is unobserved, each operator appears later with probability $1/2$ and receives expected predecessor support $3/2$ from their weight-three edge. Thus, for both intended
adopters,
\[
 q_i(L)+\frac{3}{2}
 =-1.4+\frac{3}{2}=0.1>0,
 \qquad i\in\{A,B\},
\]
verifying (SO--1). Once $A$ and $B$ adopt, operator $C$ receives support only
from $B$, so
\[
 q_C(L)+w_{BC}=-1.4+1=-0.4<0,
\]
which verifies (SO--0). Hence the strongly connected pair can achieve robust partial adoption without expanding participation to the more weakly connected operator.\exampleend

\paragraph{Weak versus exact implementation.}
Adapting the implementation argument of
\cite{MorrisOyamaTakahashi2024}, the weak inequalities
\eqref{con:so1}--\eqref{con:so0} characterise the ``closure'' of distributions
implementable under smallest-equilibrium selection. Exact implementation uses
a dominance state $\theta^D$ with $\mu(\theta^D)>0$ and
$q_i(\theta^D)>0$ for every $i$. Assigning a small positive mass to full
adoption in this state, together with strict (SO--1), removes indifference and
anchors the sequential construction. Unless stated otherwise, we use the weak
formulation (H--LP); exact claims invoke this dominance perturbation.



\section{Balancedness: When Do All-or-None Policies Suffice?}
\label{sec:balancedness}

When designing a robust recommendation policy, must the designer target
specific groups, or is it sufficient to recommend adoption either to all
agents, using a distribution over orders, or to none
(Figure~\ref{fig:problem-overview})? We answer this question under homogeneous intrinsic returns,
\begin{equation}
 q_i(\theta)=q(\theta)
 \qquad(i\in V,\ \theta\in\Theta),
 \label{eq:homogeneous-q}
\end{equation}
so agents share the same stand-alone incentive within each state but differ
in their network interactions. We first introduce balancedness as a computable property of the interaction network. We then show that it is sufficient generally, and necessary under
state-independent weights, for a prior-independent all-or-none guarantee,
before deriving a weaker test for full adoption under a specified prior.

\subsection{Balancedness as a network diagnostic}
\label{sec:balance}

For every nonempty $S\subseteq V$, define its interaction weight per agent by
\begin{equation}
 \rho_\theta(S):=\frac{W_\theta(S)}{|S|}.
 \label{eq:subgraph-density}
\end{equation}
The full-network and maximum induced-subgraph densities are
\[
 \rho_\theta(G):=\frac{W_\theta(V)}{n},
 \qquad
 \rho_\theta^*(G):=
 \max_{\varnothing\neq S\subseteq V}\rho_\theta(S).
\]

\begin{definition}[Balanced network]
\label{def:balancedness}
The weighted network in state $\theta$ is \emph{balanced} if the full vertex
set is a densest induced subgraph:
\begin{equation}
 \rho_\theta^*(G)=\rho_\theta(G).
 \label{eq:balancedness}
\end{equation}
Equivalently,
\[
 \frac{W_\theta(S)}{|S|}
 \leq
 \frac{W_\theta(V)}{n}
 \qquad
 \text{for every }\varnothing\neq S\subseteq V.
\]
Thus no proper group has greater internal interaction weight per agent than
the network as a whole.
\end{definition}

The following equivalence connects this graph property to a condition on the potential function defined in \eqref{eq:potential}.

\begin{proposition}[Balancedness and endpoint convexity]
\label{prop:balanced-potential}
Under~\eqref{eq:homogeneous-q}, the state-$\theta$ network is balanced if and
only if its potential is endpoint convex:
\begin{equation}
 \Phi_\theta(S)
 \leq
 \frac{|S|}{n}\Phi_\theta(V)
 \qquad\text{for every }S\subseteq V.
 \label{eq:potential-chord}
\end{equation}
\end{proposition}

\begin{proof}
Substituting~\eqref{eq:potential} into
\eqref{eq:potential-chord} cancels the common term
$q(\theta)|S|$, leaving  $W_\theta(S)\leq\frac{|S|}{n}W_\theta(V)$, which is precisely balancedness.
\end{proof}

\paragraph{\textbf{EV example revisited: detecting imbalance.}}
In the three-operator network, $w_{AB}=3$ and $w_{BC}=1$. Hence
\[
 \rho(G)=\frac{3+1}{3}=\frac{4}{3},
 \qquad
 \rho(\{A,B\})=\frac{3}{2}>\frac{4}{3}.
\]
The network is therefore unbalanced: the pair $\{A,B\}$ forms a denser
coordination core than the full network. The next subsection shows how balancedness
turns this observation into a formal diagnostic of when subgroup targeting
may be valuable. \exampleend

\subsection{All-or-none optimality}
\label{subsec:all-or-none}

A policy is \emph{all-or-none} if, with probability one, its terminal adopter
set is either $\varnothing$ (no adoption) or $V$ (full adoption). We first ask
when its full-adoption component can satisfy (SO--1).

Let
$y_\theta:=\sum_{\gamma:S(\gamma)=V}x_{\gamma\theta}$, where
$0\leq y_\theta\leq\mu(\theta)$, be the joint probability that state $\theta$
occurs and full adoption is recommended. Conditional on $\theta$, full
adoption is therefore recommended with probability
$y_\theta/\mu(\theta)$ whenever $\mu(\theta)>0$. The designer may distribute
each mass $y_\theta$ across different recommendation orders.

\begin{lemma}[Full-adoption order criterion]
\label{lem:full-order-criterion}
The masses $(y_\theta)_{\theta\in\Theta}$ can be distributed across
recommendation orders of $V$ so that the full-adoption recommendations satisfy
(SO--1) if and only if
\begin{equation}
 \sum_{\theta\in\Theta}y_\theta
 \left[
 |R|q(\theta)
 +W_\theta(V)-W_\theta(V\setminus R)
 \right]
 \geq0
 \quad
 \text{for every }\varnothing\neq R\subseteq V.
 \tag{FC}\label{eq:full-order-criterion}
\end{equation}
\end{lemma}

The lemma concerns only full-adoption recommendations; the no-adoption
component must separately satisfy (SO--0). For any group $R$, the bracketed
expression combines its total stand-alone incentive with all edge support
incident to its members. Weighting by $y_\theta$ and summing over states gives
the group's aggregate incentive when full adoption is recommended. Since an
edge can support only its later endpoint, (FC) requires every group to have
sufficient support under some distribution over recommendation orders.

\begin{proof}[Proof sketch]
Necessity follows by summing (SO--1) over $i\in R$, since each edge incident
to $R$ can support at most one endpoint in $R$. Conversely, the inequalities
are the max-flow/min-cut conditions for allocating edge support among agents
\cite{AhujaMagnantiOrlin1993}. Every feasible allocation is a convex
combination of acyclic orientations, each induced by a recommendation order. See Appendix~\ref{app:full-order-proof} for the full proof.
\end{proof}

We now use this criterion to show that balancedness makes partial targets
unnecessary.

\begin{theorem}[All-or-none optimality]
\label{thm:all-or-none}
Under~\eqref{eq:homogeneous-q}, suppose the weighted network is balanced in
every state and the designer maximises expected adoption \eqref{eq:designer-adoption-objective}. Every feasible
solution of~\eqref{lp:hidden-order} can then be transformed into a feasible
all-or-none policy of equal value. Hence an all-or-none optimum exists.
\end{theorem}

\begin{proof}[Proof sketch]
Replace each terminal set $S(\gamma)$ by full adoption with probability
$|S(\gamma)|/n$ and no adoption otherwise; this preserves expected adoption.
Summing (SO--1) over agents and applying endpoint convexity shows that the
resulting full-adoption masses satisfy~\eqref{eq:full-order-criterion}, so
Lemma~\ref{lem:full-order-criterion} supplies suitable recommendation orders.
Summing (SO--0) over agents outside each original target and using nonnegative
edge weights shows that the no-adoption component also satisfies (SO--0).
See Appendix~\ref{app:all-or-none-proof} for details.
\end{proof}

Thus, on a balanced network, a lottery over two population-wide outcomes can
replace any collection of partial coordination outcomes without loss. Partial
policies may tie for optimality, but they are never necessary.

\subsection{Recognition and sharpness}
\label{subsec:balanced-sharpness}

\begin{figure}[t]
    \centering
    \includegraphics[width=0.47\textwidth]
    {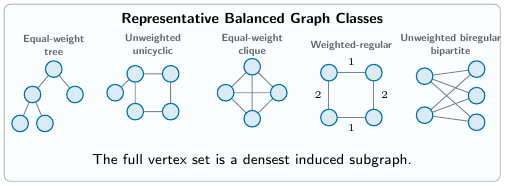}
    \caption{Representative balanced graph classes, for which the full network is
a densest induced subgraph and the all-or-none guarantee applies.}
    \label{fig:graph_classes}
\end{figure}

Balanced examples include equal-weight trees, unweighted unicyclic graphs,
equal-weight cliques, weighted-regular graphs, and unweighted biregular bipartite graphs, as illustrated in Figure~\ref{fig:graph_classes}; verification is provided in Appendix~\ref{app:balanced-classes}. Balancedness can be tested in polynomial time through a
maximum-density induced-subgraph computation~\cite{goldberg1984finding}.
Thus, conditional on a specified or estimated interaction network, it is a
computable diagnostic of whether simple all-or-none policies are guaranteed to
suffice.

The EV network shows how heterogeneous interaction strengths can break this
property even on a tree. The following result proves that such imbalance does
not merely invalidate our sufficiency proof: it creates genuine scope for
targeted coordination.

\begin{theorem}[Universal sharpness of balancedness]
\label{thm:balanced-converse}
For a state-independent weighted network $G$, the following are equivalent:
\begin{enumerate}
    \item $G$ is balanced;
    \item every finite-state instance on $G$ with homogeneous intrinsic
    returns, a full-support prior, and the dominance-state assumption admits
    an all-or-none optimum of~\eqref{lp:hidden-order}.
\end{enumerate}
If $G$ is unbalanced, moreover, there are two-state instances for which
\begin{equation}
 \frac{\operatorname{OPT}_{\mathrm{AN}}}
      {\operatorname{OPT}_{\mathrm H}}
 \longrightarrow0,
 \label{eq:aon-gap}
\end{equation}
where $\operatorname{OPT}_{\mathrm{AN}}$ and
$\operatorname{OPT}_{\mathrm H}$ denote, respectively, the optimal values
over all-or-none and unrestricted policies.
\end{theorem}

\begin{proof}[Proof sketch]
Sufficiency $(1\Rightarrow2)$ follows from
Theorem~\ref{thm:all-or-none}. For necessity $(2\Rightarrow1)$, suppose that
$G$ is unbalanced and choose $t$ strictly between the full-network density and
the maximum induced-subgraph density. Maximising $W(S)-t|S|$ identifies a
nonempty proper set $M$ that can adopt sequentially when $q=-t$, while agents
outside $M$ remain inactive.

Construct a two-state instance. In the first state, which occurs with
probability $1-\varepsilon$, the intrinsic return is $q=-t$: the dense group
$M$ can coordinate, but the full network cannot. In the second, dominance
state, which occurs with probability $\varepsilon$, adoption is intrinsically
profitable for every agent. Targeting $M$ in the first state yields a value
bounded away from zero, whereas an all-or-none policy must rely on the rare
dominance state to make full adoption sequentially obedient and therefore has
value $O(\varepsilon)$. Their ratio converges to zero as
$\varepsilon\to0$. The complete construction and bounds are provided in Appendix~\ref{app:balanced-sharpness-proof}.
\end{proof}

The theorem gives balancedness a sharp operational meaning. On balanced
networks, restricting attention to no adoption and full adoption is lossless.
On an unbalanced network, a dense core may coordinate robustly when the
entire population cannot, making the exclusion of partial outcomes arbitrarily
costly. Unbalancedness does not, however, imply that targeting is beneficial
under every prior; it identifies the possibility rather than the
instance-specific necessity of partial coordination. We next test whether full adoption remains achievable under a fixed prior.

\subsection{A prior-specific full-adoption diagnostic}
\label{subsec:prior-full-adoption}

Lemma~\ref{lem:full-order-criterion} permits arbitrary full-adoption masses
$0\leq y_\theta\leq\mu(\theta)$. Achieving full adoption with probability one in every state requires $y_\theta=\mu(\theta)$ for every $\theta$; the no-adoption component
is then absent, so (SO--0) is vacuous. Define the prior-mean primitives
\[
\widehat q:=\sum_{\theta\in\Theta}\mu(\theta)q(\theta), \hspace{0.2cm}
\widehat w_{ij}:=\sum_{\theta\in\Theta}
\mu(\theta)w_{ij}(\theta), \hspace{0.2cm}
\widehat W(T):=\hspace{-0.3cm}\sum_{\{i,j\}\in E[T]}\widehat w_{ij}.
\]
Substituting $y_\theta=\mu(\theta)$ into
Lemma~\ref{lem:full-order-criterion} and collecting these prior-weighted terms
gives the following diagnostic.

\begin{corollary}[Prior-specific full-adoption threshold]
\label{thm:prior-full-adoption}
Under the expected-adoption objective,
$\operatorname{OPT}_{\mathrm H}=1$ if and only if
\begin{equation}
 \widehat q\geq-\tau_\mu(G),
 \qquad
 \tau_\mu(G):=
 \min_{\varnothing\neq R\subseteq V}
 \frac{\widehat W(V)-\widehat W(V\setminus R)}{|R|}.
 \label{eq:prior-cascade-threshold}
\end{equation}
\end{corollary}

The minimising set is the \emph{coordination bottleneck}: the group with the
least prior-expected network support per member. Balancedness determines
whether all-or-none optimality is guaranteed across all priors, whereas
$\tau_\mu(G)$ determines whether full adoption is achievable under a fixed prior. Degree-based screening bounds for this threshold are derived
in Appendix~\ref{app:prior-threshold}.

\paragraph{\textbf{EV example revisited: a prior-specific bottleneck.}}
Let $p:=\mu(H)$. For the path with $w_{AB}=3$ and $w_{BC}=1$, the minimum
in~\eqref{eq:prior-cascade-threshold} is attained by $R=\{C\}$, so
$\tau_\mu(G)=1$: the weakly connected operator $C$ is the bottleneck. Since
$\widehat q=p-1.4(1-p)=2.4p-1.4$, full adoption is achievable with probability one if and only if
$p\geq1/6$. Under the running prior $p=0.1$, it is impossible; under a more
favourable prior it becomes achievable even though the network remains
unbalanced. \exampleend

When balancedness fails and this prior-specific test also rules out full
adoption, partial targets cannot be discarded when determining the optimum.
The designer must therefore solve the unrestricted problem
\eqref{lp:hidden-order}, whose direct formulation has factorially many variables. Section~\ref{sec:computation}
compresses this problem into an exact polynomial-size formulation.



\section{Computing Optimal Robust Policies}
\label{sec:computation}

Section~\ref{sec:balancedness} identifies when partial targets can be
discarded. Otherwise, the designer must solve the unrestricted information design
problem~\eqref{lp:hidden-order}, which has one variable for every state and
ordered subset of agents. We show that this factorial complexity is
representational rather than intrinsic. Sequential obedience depends only on
three local quantities: who adopts, which neighbouring agents adopt together,
and how much predecessor support each active edge supplies to its endpoints.
These quantities yield an exact polynomial-size formulation on arbitrary
undirected networks.

\subsection{Compressing orders into edge support}
\label{subsec:order-compression}

Fix a terminal adopter set $S$ and state $\theta$. For every active edge
$\{i,j\}\in E[S]$, whichever endpoint appears later in the recommendation order may
count the other as predecessor support. Thus the edge supplies
$w_{ij}(\theta)$ to exactly one endpoint. The complete order records more
information than sequential obedience requires: only the total support
received by each agent matters. The following lemma formalises this observation.
\begin{lemma}[Order compression]
\label{lem:order-compression}
Fix $S\subseteq V$ and state $\theta$. For each
$\{i,j\}\in E[S]$, let $z_{ij}^{i},z_{ij}^{j}\geq0$ satisfy $z_{ij}^{i}+z_{ij}^{j}=w_{ij}(\theta)$,
and define the support received by $i$ as $\ell_i:=\sum_{j:\{i,j\}\in E[S]}z_{ij}^{i}$.
There exists a distribution over recommendation orders of $S$ whose expected
predecessor-support vector is $(\ell_i)_{i\in S}$.
\end{lemma}

\begin{proof}[Proof sketch]
All possible divisions of edge support form a graphical zonotope ~\cite{Grujic2017CountingFaces}. Its
vertices correspond to acyclic orientations of $G[S]$, each of which admits a
topological order in which every edge supports its later endpoint. Since
every point of the zonotope is a convex combination of its vertices, the
desired support vector is generated by a distribution over recommendation orders. A
complete proof is provided in Appendix~\ref{app:order-compression-proof}.
\end{proof}

Consequently, recommendation orders can be replaced exactly by edge-level support
variables. For arbitrary terminal-set objectives, this reduces the factorial
order space to a single-exponential formulation indexed by subsets. For
node-additive objectives, the next subsection also eliminates terminal-set
enumeration, yielding a polynomial-size formulation.

\subsection{A polynomial-size marginal formulation}
\label{subsec:polynomial-formulation}

For each state $\theta$ and agent $i$, define the joint adoption mass $r_{i\theta}:=\Pr(\theta,\ i\text{ adopts})$. For every edge $\{i,j\}\in E$, define its co-adoption mass $b_{ij,\theta}:= \Pr(\theta,\ i\text{ and }j\text{ adopt})$.
Finally, let
\begin{equation}
h_{ij,\theta}^{i}
:=
w_{ij}(\theta)
\sum_{\substack{\gamma:\ i,j\in S(\gamma)\\ j\in P_i(\gamma)}}
x_{\gamma\theta}
\label{eq:edge-support-mass}
\end{equation}
denote the predecessor-support mass that edge $\{i,j\}$ supplies to $i$:
the edge weight multiplied by the joint probability that state $\theta$
occurs, both endpoints adopt, and $j$ precedes $i$. In short, $r$ records individual adoption, $b$ records neighbouring co-adoption, and $h$ records how active
edges support sequential adoption.

We consider state-dependent node-additive objectives 
\[
v(S,\theta) = c_\theta+ \sum_{i\in V}\alpha_{i\theta}\mathbf{1}\{i\in S\}.
\]
Expected adoption is the special case obtained by taking $c_\theta=0$ and
$\alpha_{i\theta}=1/n$. Since $c_\theta$ is independent of the policy, it can
be omitted from the optimisation. The compressed formulation is
\begin{equation}
\begin{aligned}
\max_{r,b,h}\quad&
\sum_{\theta\in\Theta}\sum_{i\in V}
\alpha_{i\theta}r_{i\theta}
\\
\text{s.t.}\quad
&0\leq r_{i\theta}\leq\mu(\theta),
\\
&0\leq b_{ij,\theta}\leq r_{i\theta},
\qquad b_{ij,\theta}\leq r_{j\theta}, \qquad b_{ij,\theta}\geq
r_{i\theta}+r_{j\theta}-\mu(\theta),
\\
&h_{ij,\theta}^{i}+h_{ij,\theta}^{j}
=w_{ij}(\theta)b_{ij,\theta}, \qquad h_{ij,\theta}^{i},h_{ij,\theta}^{j}\geq0,
\\
&\sum_{\theta\in\Theta}
\left[
q_i(\theta)r_{i\theta}
+\sum_{j\in N(i)}h_{ij,\theta}^{i}
\right]\geq0,
\\
&\sum_{\theta\in\Theta}
\left[
q_i(\theta)\bigl(\mu(\theta)-r_{i\theta}\bigr)
+\sum_{j\in N(i)}
w_{ij}(\theta)\bigl(r_{j\theta}-b_{ij,\theta}\bigr)
\right]\leq0.
\end{aligned}
\tag{G--LP}\label{eq:graphical-lp}
\end{equation}
The node bounds apply to each $(i,\theta)$, the edge conditions to each
$(\{i,j\},\theta)$, and the final two inequalities to each agent $i$. The
bounds on $b_{ij,\theta}$ enforce consistency of the binary co-adoption
marginals, while the equality involving $h$ divides each active edge's support
between its endpoints. The final inequalities are the marginal forms of
(SO--1) and (SO--0).

\vspace{-0.15cm}

\paragraph{\textbf{EV example revisited: edge-level compression.}}
Consider the partial policy targeting $\{A,B\}$ in state $L$ and assigning
equal probability to orders $(A,B)$ and $(B,A)$. Its nonzero node and edge
masses are $r_{A,L}=r_{B,L}=b_{AB,L}=\mu(L)=0.9$. The active $A$--$B$ edge carries total support
$w_{AB}b_{AB,L}=3(0.9)=2.7$, divided equally as
$h_{AB,L}^{A}=h_{AB,L}^{B}=1.35$. Each core agent therefore obtains adoption
surplus $-1.4(0.9)+1.35=0.09>0$. For $C$, the non-adoption surplus is
$-1.4(0.9)+1(0.9-0)=-0.36<0$. Thus the compressed variables certify adoption
by the core and non-adoption by the periphery without recording either recommendation order explicitly. \exampleend

\subsection{Exactness and reconstruction}
\label{subsec:exact-reconstruction}

The key question is whether this compression is exact: can all adoption marginals feasible in (G--LP) be generated by a genuine
recommendation policy? The next theorem answers affirmatively.

\begin{theorem}[Polynomial-size robust information design]
\label{thm:polynomial-network-lp}
For any undirected network with nonnegative symmetric, possibly
state-dependent weights, (G--LP) and (H--LP) have the same feasible adoption
marginals $(r_{i\theta})_{i,\theta}$ and hence the same value for every
node-additive objective. Moreover, (G--LP) has
$O\!\left(|\Theta|(|V|+|E|)\right)$ variables and constraints.
\end{theorem}

\vspace{-0.25cm}

\begin{proof}[Proof sketch]
The forward direction is immediate from the construction of (G--LP): aggregating any feasible recommendation policy into its node-adoption, edge-co-adoption, and predecessor-support marginals yields a feasible $(r,b,h)$ with the same adoption marginals. For the converse, begin with a feasible $(r,b,h)$ and increase each co-adoption mass to
$\min\{r_{i\theta},r_{j\theta}\}$; distributing the additional edge support
between its endpoints preserves feasibility. A common-threshold coupling then
constructs terminal adopter sets with exactly these node and co-adoption
marginals. Finally, Lemma~\ref{lem:order-compression} converts the edge-support
allocation for each realised set into a distribution over genuine recommendation
orders. The reconstructed policy preserves all adoption marginals and
therefore every node-additive objective. Full details are given in Appendix~\ref{app:polynomial-formulation-proof}.
\end{proof}

\begin{figure*}[ht]
    \centering
    \includegraphics[width=\textwidth]
    {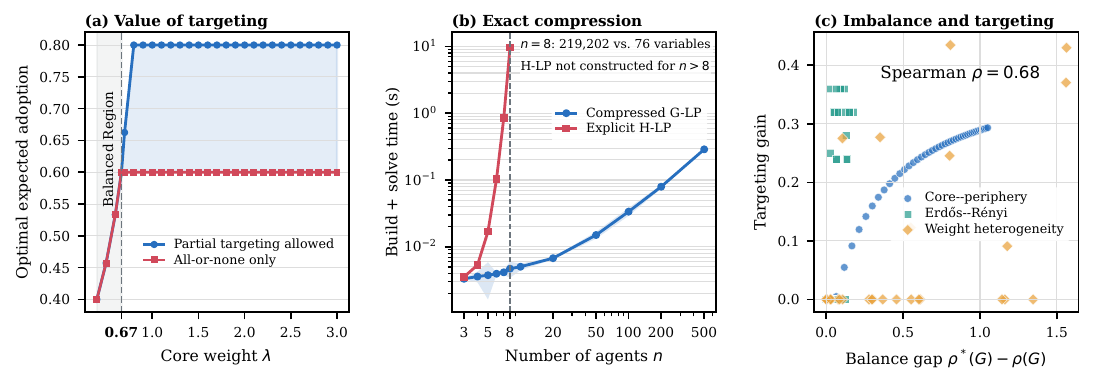}
    \caption{Computational evaluation. (a) Targeting becomes valuable beyond the
balancedness boundary. (b) Median build-and-solve time over 20 runs; bands
show one sample standard deviation. H--LP becomes impractical beyond $n=8$,
whereas G--LP scales to $n=500$. (c) Across 150 instances from three network
families, balance gap and targeting gain are positively correlated, with
substantial family-level variation.}
    \label{fig:numerical-results}
\end{figure*}

The theorem establishes equality, not merely an upper bound or relaxation:
solving (G--LP) gives the optimal value of the original information design problem
(H--LP). It also provides a procedure for reconstructing an implementable
policy from the compressed solution. Thus, although (H--LP) has factorially
many variables, its optimal value and an optimal policy can be computed in
polynomial time by solving the equivalent polynomial-size (G--LP). Node
additivity is essential because it allows the designer's objective to be
evaluated entirely from the adoption marginals $r$.

\subsection{Nested optimal policies}
\label{subsec:nested-policies}

The threshold coupling introduced in the proof sketch of
Theorem~\ref{thm:polynomial-network-lp}, and developed fully in Appendix~\ref{app:polynomial-formulation-proof}, yields additional structure: optimal terminal adopter
sets can be chosen to form a nested hierarchy within each state.

\begin{corollary}[Nested optimal policies]
\label{cor:nested-optimal-policies}
For every node-additive objective, an optimal robust policy exists such that,
within each state, agents can be ordered $i_1,\ldots,i_n$ and every terminal
adopter set used by the policy is a prefix of this order: $\varnothing, \{i_1\}, \{i_1,i_2\},\ldots$, $\{i_1,\ldots,i_n\}$.
Some prefixes may be skipped, so at most $n+1$ terminal adopter sets are
required per state. In particular, the sets are nested: for any two sets
$S$ and $T$ used in the same state, either $S\subseteq T$ or $T\subseteq S$.
\end{corollary}

\begin{proof}
Take an optimal solution $(r,b,h)$ of (G--LP). For each state $\theta$, let
$t_{i\theta}:=r_{i\theta}/\mu(\theta)$, rank agents in decreasing order of
$t_{i\theta}$, draw $U\sim\operatorname{Unif}[0,1]$, and set
$S_\theta(U):=\{i:U\leq t_{i\theta}\}$. This preserves adoption marginals because $\Pr(i\in S_\theta(U)\mid\theta)=t_{i\theta}$. Each realised set is a
prefix of this ranking, so at most $n+1$ sets form a chain. 
The reconstruction in Theorem~\ref{thm:polynomial-network-lp} equips these
sets with recommendation orders while preserving feasibility and optimality.
\end{proof}

This nestedness lets the designer organise coordination as a hierarchy of
expanding groups. Lemma~\ref{lem:order-compression} supplies recommendation orders for
each group, while Appendix~\ref{app:nested-representation} shows that the resulting optimal
policy has a polynomial-size representation.

\paragraph{Take-home message.}
Balancedness determines when partial outcomes can be ignored; otherwise,
(G--LP) computes an optimal policy. Its local node, edge, and support
variables avoid combinatorial enumeration without weakening robustness.


\section{Numerical Experiments}
\label{sec:experiments}

We conduct three experiments: the first two test the balancedness boundary
and practical scalability of exact compression (G--LP), while the third explores
whether the \emph{degree} of imbalance is associated with targeting gain.
All experiments maximise expected adoption under the two-state EV
specification $\mu(H)=0.1$, $\mu(L)=0.9$, $q(H)=1$, and $q(L)=-1.4$.

\paragraph{The balancedness boundary.}
We first consider eight agents comprising a four-agent clique and four
peripheral agents, each connected to one clique member. Peripheral edges have
weight $w=1$ and clique edges have $w=\lambda$. The clique and full-network
densities are $3\lambda/2$ and $(6\lambda+4)/8$, respectively, so the network
is balanced exactly when $\lambda\leq2/3$. Figure~\ref{fig:numerical-results}(a) shows that, throughout the balanced region, allowing partial targeting provides no improvement over the best all-or-none policy, as predicted by Theorem~\ref{thm:all-or-none}. Beyond the boundary, the curves separate because the dense core can sustain robust partial adoption unavailable to an all-or-none policy. At $\lambda=0.8$, for example, targeting raises
expected adoption from $0.60$ to $0.80$. Thus balancedness pinpoints the threshold beyond
which network-aware targeting becomes valuable.

\paragraph{Scalability of exact compression.}
Figure~\ref{fig:numerical-results}(b) compares H--LP and G--LP on
core--periphery networks up to $n=8$, then extends G--LP to $n=500$. Where
comparable, both formulations return the same optimum, confirming
Theorem~\ref{thm:polynomial-network-lp}. We report median build-and-solve time
over 20 runs, with bands showing one sample standard deviation. At $n=8$,
H--LP has $219{,}202$ variables versus $76$ for G--LP and is over three
orders of magnitude slower; we therefore do not construct it beyond this
point. At $n=500$, G--LP has $4{,}012$ variables, $5{,}016$ linear
constraints, and solves in approximately $0.3$ seconds. Thus compression
makes exact robust optimisation practical beyond the reach of explicit order
enumeration.

\paragraph{Imbalance and targeting gain.}
Theorem~\ref{thm:balanced-converse} establishes that imbalance creates the
\emph{possibility} of large gains from partial coordination, but does not say
whether the magnitude of imbalance predicts the gain in a particular
instance. We investigate this question using 150 networks with $n=10$: 50
core--periphery instances with varying core strength, 50 connected
Erdős--Rényi instances with varying edge probability, and 50 instances with
increasing edge-weight heterogeneity. Mean edge weight is normalised, and the
prior and intrinsic returns are held fixed. For each network, we compute the
exact balance gap $\rho^*(G)-\rho(G)$ and targeting gain
$\operatorname{OPT}_{\mathrm H}-\operatorname{OPT}_{\mathrm{AN}}$.

Figure~\ref{fig:numerical-results}(c) shows a positive but heterogeneous rank
association, summarised by the pooled Spearman coefficient $\rho=0.68$. The controlled
core--periphery family exhibits the clearest relationship, whereas the random
and weight-heterogeneous families are more dispersed; within the latter, the
rank correlation is $\rho=0.55$. The balance gap is therefore informative
about targeting value but does not determine it: the location of the dense
region and network bottlenecks also matter. Consistent with the theory, zero
gap implies zero gain, whereas a positive gap creates scope, not a guarantee,
for partial coordination.

\section{Conclusion}
\label{sec:conclusion}

We studied robust information design when agents interact through local
strategic complementarities and conservatively select the smallest
equilibrium. Moving from global to network-dependent interactions changes
both the structure of optimal recommendations and the difficulty of computing
them. We identified \emph{balancedness}, a polynomially testable property of
the weighted interaction network, as the exact boundary for a
prior-independent all-or-none guarantee under homogeneous intrinsic returns.
When balancedness fails, a dense subgroup may coordinate robustly even when network-wide coordination is unattainable, and excluding such partial outcomes can be arbitrarily costly. Our prior-specific threshold further determines when full adoption remains achievable and identifies the group that obstructs network-wide adoption.

Despite this richer policy structure, robust coordination remains tractable.
We compressed the factorial recommendation-order formulation into an exact
polynomial-size linear programme for arbitrary undirected networks with
nonnegative symmetric weights and node-additive objectives. The formulation preserves feasible adoption marginals and hence the optimal
value, and admits an optimal policy supported on nested adopter sets. Our experiments show that the balance gap is informative, though not sufficient, for predicting targeting value, and that the compressed formulation remains practical on sparse networks with up to $500$ agents.

Together, these results make network structure both a diagnostic and a
computational resource for information-guided coordination in multi-agent
systems. They provide a foundation for extending the structural characterisations to
heterogeneous intrinsic incentives, and for studying directed or asymmetric
interactions, richer designer objectives, and settings in which the
interaction network must be learned from data.











\begin{acks}
This paper has been accepted at the 26th International Conference on 
Autonomous Agents and Multiagent Systems (AAMAS 2027). We thank the reviewers for their helpful comments.
\end{acks}



\bibliographystyle{ACM-Reference-Format} 
\bibliography{sample}



\clearpage
\appendix

\setcounter{equation}{0}
\renewcommand{\theequation}{S\arabic{equation}}
\renewcommand{\theHequation}{S\arabic{equation}}

This appendix provides complete proofs and additional derivations for the
structural and computational results stated in the main text.
Appendix~\ref{sec:ai-disclosure} is a declaration of how AI tools were used in
preparing this work.

\section{Additional Proofs for the Balancedness Results}
\label{app:balancedness}

\subsection{Full-adoption order criterion}
\label{app:full-order-proof}

\begin{proof}[Proof of Lemma~\ref{lem:full-order-criterion}]
Define
\[
 Q:=\sum_{\theta\in\Theta}y_\theta q(\theta),
 \qquad
 c_{ij}:=\sum_{\theta\in\Theta}y_\theta w_{ij}(\theta).
\]
Thus $c_{ij}$ is the total expected support carried by edge $\{i,j\}$ on
events in which full adoption is recommended.

For necessity, fix a nonempty $R\subseteq V$ and sum (SO--1) over $i\in R$.
The intrinsic terms sum to $|R|Q$. In any recommendation order, an edge supports only
its later endpoint. It can therefore contribute to agents in $R$ only if it
has at least one endpoint in $R$, and by at most its full weight. Hence
\[
 0
 \leq
 \sum_{i\in R}\text{(sequential-obedience surplus of $i$)}
 \leq
 |R|Q+\hspace{-0.3cm}
 \sum_{\{i,j\}:\{i,j\}\cap R\neq\varnothing}\hspace{-0.2cm}c_{ij}.
\]
The edge sum equals
\[
 \sum_{\theta\in\Theta}y_\theta
 \bigl[W_\theta(V)-W_\theta(V\setminus R)\bigr],
\]
which gives~\eqref{eq:full-order-criterion}.

For sufficiency, if $Q\geq0$, every agent satisfies adoption obedience even
without network support. Suppose instead that $Q<0$ and set $d:=-Q$. Consider
a flow network containing one node for each edge $\{i,j\}\in E$, one node for
each agent, and a sink. Edge node $\{i,j\}$ has supply $c_{ij}$ and can send
it to either endpoint; each agent must receive at least $d$. By the
max-flow/min-cut theorem, such an allocation exists if and only if, for every
nonempty $R\subseteq V$,
\[
 |R|d
 \leq
 \sum_{\{i,j\}:\{i,j\}\cap R\neq\varnothing}c_{ij}.
\]
These are exactly the inequalities in~\eqref{eq:full-order-criterion}
\cite{AhujaMagnantiOrlin1993}.

A feasible flow divides each edge's support between its endpoints, producing
a node-support vector in the graphical zonotope
\[
 \sum_{\{i,j\}\in E}
 c_{ij}\operatorname{conv}\{\mathbf e_i,\mathbf e_j\}.
\]
The vertices of this zonotope correspond to acyclic orientations of the
graph~\cite{Grujic2017CountingFaces}. Each such orientation admits a
topological order in which every edge supports its later endpoint. Since
every point of a polytope is a convex combination of its vertices, the
feasible allocation is generated by a distribution over recommendation orders. These
orders give every agent the support required by (SO--1).
\end{proof}

\subsection{All-or-none optimality}
\label{app:all-or-none-proof}

\begin{proof}[Proof of Theorem~\ref{thm:all-or-none}]
Let $x$ be feasible for~\eqref{lp:hidden-order} and write
$s_\gamma:=|S(\gamma)|$. Replace each outcome $(\gamma,\theta)$ by full
adoption with probability $s_\gamma/n$ and no adoption otherwise. The
resulting joint state masses are
\begin{equation}
 y_\theta:=
 \sum_{\gamma\in\Gamma}\frac{s_\gamma}{n}x_{\gamma\theta},
 \qquad
 z_\theta:=\mu(\theta)-y_\theta.
 \label{eq:supp-aon-masses}
\end{equation}
Because full adoption has value one and no adoption has value zero, the
transformation preserves expected adoption.

Summing (SO--1) over all agents counts each edge in $E[S(\gamma)]$ exactly
once, at its later endpoint. Thus
\[
 0\leq
 \sum_{\theta,\gamma}
 x_{\gamma\theta}\Phi_\theta(S(\gamma)).
\]
By Proposition~\ref{prop:balanced-potential},
\[
 \Phi_\theta(S(\gamma))
 \leq
 \frac{s_\gamma}{n}\Phi_\theta(V),
\]
and hence
\begin{equation}
 0\leq
 \sum_{\theta,\gamma}
 x_{\gamma\theta}\Phi_\theta(S(\gamma))
 \leq
 \sum_\theta y_\theta\Phi_\theta(V)
 =:A.
 \label{eq:supp-aon-positive-potential}
\end{equation}

Fix $\varnothing\neq R\subseteq V$. Applying endpoint convexity to
$V\setminus R$ gives
\[
 \Phi_\theta(V)-\Phi_\theta(V\setminus R)
 \geq
 \frac{|R|}{n}\Phi_\theta(V).
\]
Under homogeneous intrinsic returns, the left-hand side equals
\[
 |R|q(\theta)+W_\theta(V)-W_\theta(V\setminus R).
\]
Multiplying by $y_\theta$, summing over states, and using
\eqref{eq:supp-aon-positive-potential} yields
\[
 \sum_\theta y_\theta
 \left[
 |R|q(\theta)+W_\theta(V)-W_\theta(V\setminus R)
 \right]
 \geq
 \frac{|R|}{n}A
 \geq0.
\]
Lemma~\ref{lem:full-order-criterion} therefore supplies a distribution over
recommendation orders satisfying adoption obedience for the full-adoption
recommendations.

It remains to verify the no-adoption recommendations. Summing (SO--0) over
all agents outside $S(\gamma)$ gives
\[
 0\geq
 \sum_{\theta,\gamma}x_{\gamma\theta}
 \left[
 (n-s_\gamma)q(\theta)+
 W_\theta(S(\gamma),V\setminus S(\gamma))
 \right],
\]
where $W_\theta(S,V\setminus S)$ is the total weight of edges crossing from
$S$ to its complement. Since these weights are nonnegative,
\[
 0
 \geq
 \sum_{\theta,\gamma}x_{\gamma\theta}(n-s_\gamma)q(\theta)
 =
 n\sum_\theta z_\theta q(\theta),
\]
where the equality follows from~\eqref{eq:supp-aon-masses}. This is the
non-adoption constraint for the transformed policy. The all-or-none policy is
therefore feasible and has the same value as $x$.
\end{proof}

\subsection{Representative balanced graph classes}
\label{app:balanced-classes}

We verify the examples stated in Section~\ref{subsec:balanced-sharpness}.

\paragraph{Equal-weight trees.}
If every edge has weight $w$, then $W(V)=w(n-1)$. An induced forest on $s$
vertices has at most $s-1$ edges, so
\[
 \frac{W(S)}{|S|}
 \leq
 w\frac{s-1}{s}
 \leq
 w\frac{n-1}{n}
 =
 \frac{W(V)}{n}.
\]

\paragraph{Unweighted unicyclic graphs.}
The full graph has $n$ edges and density one. Every induced subgraph on $s$
vertices has at most $s$ edges and hence density at most one.

\paragraph{Equal-weight cliques.}
For an induced clique on $s$ vertices,
\[
 \frac{W(S)}{|S|}
 =
 \frac{w(s-1)}{2}
 \leq
 \frac{w(n-1)}{2}
 =
 \frac{W(V)}{n}.
\]

\paragraph{Weighted-regular graphs.}
If every vertex has weighted degree $d$, then $W(V)/n=d/2$. For every
$S\subseteq V$,
\[
 2W(S)\leq\sum_{i\in S}d=d|S|,
\]
so $W(S)/|S|\leq d/2$.

\paragraph{Unweighted biregular bipartite graphs.}
Let the two vertex classes have sizes $n_L$ and $n_R$ and degrees $d_L$
and $d_R$, respectively. Since the graph is unweighted,
\[
 W(V)=|E|=:m=d_Ln_L=d_Rn_R,
 \qquad |V|=n_L+n_R.
\]
Consider a nonempty set $S$ containing $\ell$ left and $r$ right vertices,
and let $e$ be the number of edges induced by $S$. Then $W(S)=e$. Each
induced edge is incident to a selected vertex on both sides, so
\[
 e\leq d_L\ell,
 \qquad
 e\leq d_Rr.
\]
If $e=0$, the balancedness inequality is immediate. Otherwise,
$\ell\geq e/d_L$ and $r\geq e/d_R$, and hence
\[
 \frac{W(S)}{|S|}
 =
 \frac{e}{\ell+r}
 \leq
 \frac{1}{1/d_L+1/d_R}
 =
 \frac{d_Ld_R}{d_L+d_R}.
\]
Moreover, using $n_L=m/d_L$ and $n_R=m/d_R$,
\[
 \frac{W(V)}{|V|}
 =
 \frac{m}{n_L+n_R}
 =
 \frac{1}{1/d_L+1/d_R}
 =
 \frac{d_Ld_R}{d_L+d_R}.
\]
Therefore $W(S)/|S|\leq W(V)/|V|$ for every nonempty
$S\subseteq V$, so the graph is balanced.

\subsection{Universal sharpness of balancedness}
\label{app:balanced-sharpness-proof}

\begin{proof}[Proof of Theorem~\ref{thm:balanced-converse}]
Theorem~\ref{thm:all-or-none} establishes that balancedness implies the
universal all-or-none property.

For the converse, let
\[
 \rho:=\frac{W(V)}{n},
 \qquad
 \rho^*:=\max_{\varnothing\neq S\subseteq V}\frac{W(S)}{|S|},
\]
and suppose that $\rho^*>\rho$. Choose $t\in(\rho,\rho^*)$ and define
\[
 F_t(S):=W(S)-t|S|.
\]
For any $A,B\subseteq V$,
\[
 F_t(A\cup B)+F_t(A\cap B)-F_t(A)-F_t(B)
 =
 \sum_{\substack{\{i,j\}\in E:\\
 i\in A\setminus B,\ j\in B\setminus A}}w_{ij}
 \geq0.
\]
Hence, if $A$ and $B$ maximise $F_t$, the displayed inequality forces
$A\cup B$ and $A\cap B$ to maximise it as well. Since $V$ is finite, the
union of all maximisers is itself a maximiser and contains every other
maximiser. Let $M$ denote this greatest maximiser.

Because $t<\rho^*$, some set has positive $F_t$, whereas
\[
 F_t(V)=W(V)-t|V|=n(\rho-t)<0.
\]
Therefore $\varnothing\neq M\subsetneq V$.

For every nonempty $R\subseteq M$, optimality of $M$ relative to
$M\setminus R$ gives
\[
 W(M)-W(M\setminus R)\geq t|R|.
\]
These are precisely the full-adoption order conditions on the induced network
$G[M]$ when the common intrinsic return is $-t$. Applying
Lemma~\ref{lem:full-order-criterion} to $G[M]$ therefore gives a distribution
over recommendation orders under which all members of $M$ adopt
sequentially.

For any $i\notin M$, the greatest-maximiser property implies that
$M\cup\{i\}$ is not a maximiser. Hence
\[
 F_t(M\cup\{i\})-F_t(M)
 =
 -t+\sum_{j\in M}w_{ij}
 <0.
\]
Thus every agent outside $M$ prefers not to adopt after all members of $M$
have adopted. Consequently, $M$ is a feasible partial target when the
intrinsic return is $-t$.

Now consider two states $B,D$ with
\[
 q(B)=-t,\quad q(D)=1,\quad
 \mu(B)=1-\varepsilon,\quad \mu(D)=\varepsilon,
 \quad \varepsilon\in(0,1).
\]
In state $B$, the preceding argument supports target $M$. In state $D$,
adoption is strictly profitable without network support, so full adoption is
feasible under any recommendation order. Recommending $M$ in state $B$ and
$V$ in state $D$ therefore yields a feasible policy with value
\begin{equation}
 L_\varepsilon
 :=
 (1-\varepsilon)\frac{|M|}{n}+\varepsilon,
 \qquad
 \operatorname{OPT}_{\mathrm H}\geq L_\varepsilon.
 \label{eq:supp-unrestricted-lower-bound}
\end{equation}
State $D$ also satisfies the dominance-state assumption.

Let $y_B,y_D$ be the joint full-adoption masses of an optimal all-or-none
policy. Summing (SO--1) over all agents and dividing by $n$ gives
\[
 0\leq y_D(1+\rho)+y_B(\rho-t).
\]
Since $t>\rho$,
\[
 y_B\leq y_D\frac{1+\rho}{t-\rho}.
\]
Moreover, $y_D\leq\mu(D)=\varepsilon$. Since the value of the policy is
$y_B+y_D$,
\begin{equation}
 \operatorname{OPT}_{\mathrm{AN}}
 =
 y_B+y_D
 \leq
 \varepsilon\left(1+\frac{1+\rho}{t-\rho}\right).
 \label{eq:supp-aon-upper-bound}
\end{equation}
Combining the two bounds yields
\[
 \frac{\operatorname{OPT}_{\mathrm{AN}}}
      {\operatorname{OPT}_{\mathrm H}}
 \leq
 \frac{
 \varepsilon\left(1+\frac{1+\rho}{t-\rho}\right)
 }{L_\varepsilon}
 \longrightarrow0,
\]
because $L_\varepsilon\to|M|/n>0$ as $\varepsilon\to0$. This proves
necessity and~\eqref{eq:aon-gap}.
\end{proof}

\subsection{Prior-specific full-adoption diagnostic}
\label{app:prior-threshold}

\begin{proof}[Proof of Corollary~\ref{thm:prior-full-adoption}]
Expected adoption equals one if and only if the terminal adopter set is $V$
with probability one. Hence $y_\theta=\mu(\theta)$ for every state.
Substituting these masses into~\eqref{eq:full-order-criterion} gives
\[
 |R|\widehat q+
 \widehat W(V)-\widehat W(V\setminus R)\geq0
 \qquad
 \text{for every }\varnothing\neq R\subseteq V.
\]
Dividing by $|R|$ and taking the minimum over $R$ yields
\eqref{eq:prior-cascade-threshold}. Conversely, if this threshold condition
holds, Lemma~\ref{lem:full-order-criterion} provides recommendation orders supporting
full adoption. Since expected adoption is bounded above by one, the resulting
policy is optimal.
\end{proof}

For the screening bounds, define the prior-mean weighted degrees
\[
 \widehat d_i:=\sum_{j\in N(i)}\widehat w_{ij},
 \qquad
 \widehat\delta:=\min_{i\in V}\widehat d_i.
\]

\begin{proposition}[Bounds on the prior-specific threshold]
\label{prop:supp-prior-screening-bounds}
The prior-specific threshold satisfies
\begin{equation}
 \frac{\widehat\delta}{2}
 \leq
 \tau_\mu(G)
 \leq
 \min\left\{
 \widehat\delta,\frac{\widehat W(V)}{n}
 \right\}.
 \label{eq:supp-cascade-threshold-bounds}
\end{equation}
Consequently, $\widehat q\geq-\widehat\delta/2$ guarantees full adoption,
whereas
\[
 \widehat q<
 -\min\left\{
 \widehat\delta,\frac{\widehat W(V)}{n}
 \right\}
\]
rules it out.
\end{proposition}

\begin{proof}
For the first upper bound, choose $R=\{i\}$ for an agent with minimum
prior-mean weighted degree. Then
\[
 \frac{\widehat W(V)-\widehat W(V\setminus R)}{|R|}
 =
 \widehat d_i
 =
 \widehat\delta.
\]
Choosing $R=V$ gives the second upper bound
$\tau_\mu(G)\leq\widehat W(V)/n$.

For the lower bound, let $\widehat W(R,V\setminus R)$ denote the prior-mean
weight of edges crossing from $R$ to its complement. For every nonempty
$R$,
\begin{align*}
 \widehat W(V)-\widehat W(V\setminus R)
 &=
 \widehat W(R)+\widehat W(R,V\setminus R)\\
 &\geq
 \frac12\left[2\widehat W(R)+\widehat W(R,V\setminus R)\right]\\
 &=
 \frac12\sum_{i\in R}\widehat d_i
 \geq
 \frac{|R|\widehat\delta}{2}.
\end{align*}
Dividing by $|R|$ and minimising over nonempty $R$ proves the lower bound.
The screening implications follow from
$\widehat q\geq-\tau_\mu(G)$.
\end{proof}

\paragraph{Extended EV calculation.}
For the three-operator path with $w_{AB}=3$ and $w_{BC}=1$,
\[
 \widehat d_A=3,
 \qquad
 \widehat d_B=4,
 \qquad
 \widehat d_C=1.
\]
Thus $\widehat\delta=1$ and $\widehat W(V)/n=4/3$, so
Proposition~\ref{prop:supp-prior-screening-bounds} gives
\[
 \frac12\leq\tau_\mu(G)\leq1.
\]
Taking $R=\{C\}$ attains the upper bound, hence $\tau_\mu(G)=1$ and $C$ is
the exact bottleneck. If $p:=\mu(H)$, then
\[
 \widehat q=p-1.4(1-p)=2.4p-1.4.
\]
The exact condition $\widehat q\geq-1$ is equivalent to $p\geq1/6$. By
comparison, the coarse sufficient condition
$\widehat q\geq-\widehat\delta/2=-1/2$ requires $p\geq3/8$. The bounds
therefore rule out full adoption for $p<1/6$ and certify it for
$p\geq3/8$, while the exact bottleneck resolves the intermediate range and
establishes feasibility throughout $p\geq1/6$. Under the running prior
$p=0.1$, $\widehat q=-1.16<-1$, so full adoption is impossible.

\section{Additional Proofs for the Computational Results}
\label{app:computation}

\subsection{Order-compression lemma}
\label{app:order-compression-proof}

\begin{proof}[Proof of Lemma~\ref{lem:order-compression}]
For each $i\in S$, let $\mathbf e_i$ denote the corresponding unit vector.
The possible contribution of edge $\{i,j\}\in E[S]$ to the node-support
vector is the line segment
\[
 w_{ij}(\theta)\operatorname{conv}\{\mathbf e_i,\mathbf e_j\}.
\]
Consequently, all support vectors obtained by fractionally dividing active
edge weights between their endpoints form the graphical zonotope
\begin{equation}
 \mathcal Z_\theta(S)
 :=
 \sum_{\{i,j\}\in E[S]}
 w_{ij}(\theta)\operatorname{conv}\{\mathbf e_i,\mathbf e_j\}.
 \label{eq:supp-graphical-zonotope}
\end{equation}
The vector $(\ell_i)_{i\in S}$ in the lemma belongs to
$\mathcal Z_\theta(S)$ by construction.

The vertices of a graphical zonotope correspond to acyclic orientations of
the underlying graph~\cite{Grujic2017CountingFaces}. Given such an
orientation of $G[S]$, choose a consistent topological order and place the
tail of each directed edge before its head. Every edge then contributes its
weight to its later endpoint, so the associated zonotope vertex is the
predecessor-support vector generated by that recommendation order.

Every point of a polytope is a convex combination of its vertices. Hence
$(\ell_i)_{i\in S}$ is a convex combination of support vectors generated by
acyclic orientations, and therefore by recommendation orders of $S$. Using the
coefficients of this convex combination as probabilities gives the required
distribution.
\end{proof}

\subsection{Polynomial-size formulation}
\label{app:polynomial-formulation-proof}

\begin{proof}[Proof of Theorem~\ref{thm:polynomial-network-lp}]
We prove both directions.

\paragraph{From recommendation-order policies to marginal solutions.}
Let $x$ be feasible for (H--LP), and construct $r$, $b$, and $h$ from $x$ as
in Section~\ref{subsec:polynomial-formulation}. Their probability
bounds and consistency inequalities follow from their definitions. Whenever
both endpoints of an edge adopt, exactly one appears later in the recommendation
order. Therefore,
\[
 h_{ij,\theta}^{i}+h_{ij,\theta}^{j}
 =
 w_{ij}(\theta)b_{ij,\theta}.
\]
Aggregating (SO--1) over outcomes in which $i$ adopts gives
\[
 \sum_{\theta\in\Theta}
 \left[
 q_i(\theta)r_{i\theta}
 +\sum_{j\in N(i)}h_{ij,\theta}^{i}
 \right]\geq0.
\]
When $i$ does not adopt, the joint mass in which its neighbour $j$ adopts is
$r_{j\theta}-b_{ij,\theta}$. Aggregating (SO--0) therefore gives the final
constraint of (G--LP). Thus every feasible recommendation-order policy induces a
feasible marginal solution with the same adoption marginals.

\paragraph{Saturating co-adoption.}
Conversely, let $(r,b,h)$ be feasible for (G--LP). For every edge and state,
define
\[
 \widehat b_{ij,\theta}:=\min\{r_{i\theta},r_{j\theta}\},
 \qquad
 \Delta_{ij,\theta}:=\widehat b_{ij,\theta}-b_{ij,\theta}\geq0.
\]
Split the additional support equally between the endpoints:
\begin{align}
 \widehat h_{ij,\theta}^{i}
 &:=h_{ij,\theta}^{i}
 +\frac12w_{ij}(\theta)\Delta_{ij,\theta},
 \nonumber\\
 \widehat h_{ij,\theta}^{j}
 &:=h_{ij,\theta}^{j}
 +\frac12w_{ij}(\theta)\Delta_{ij,\theta}.
 \label{eq:supp-saturated-support}
\end{align}
Then
\[
 \widehat h_{ij,\theta}^{i}+\widehat h_{ij,\theta}^{j}
 =
 w_{ij}(\theta)\widehat b_{ij,\theta}.
\]
The adoption constraints are weakly relaxed because only nonnegative
predecessor support has been added. The non-adoption constraints are also
weakly relaxed because
\[
 r_{j\theta}-\widehat b_{ij,\theta}
 \leq
 r_{j\theta}-b_{ij,\theta}.
\]
Hence $(r,\widehat b,\widehat h)$ remains feasible and has the same objective
value.

\paragraph{Constructing terminal adopter sets.}
Fix a state $\theta$ with $\mu(\theta)>0$, draw
$U\sim\operatorname{Unif}[0,1]$, and define
\begin{equation}
 S_\theta(U)
 :=
 \left\{
 i\in V:
 U\leq\frac{r_{i\theta}}{\mu(\theta)}
 \right\}.
 \label{eq:supp-threshold-coupling}
\end{equation}
States with $\mu(\theta)=0$ can be omitted. For every agent,
\[
 \Pr(\theta,\ i\in S_\theta(U))
 =
 \mu(\theta)\frac{r_{i\theta}}{\mu(\theta)}
 =
 r_{i\theta}.
\]
For every edge $\{i,j\}$,
\begin{align*}
 \Pr(\theta,\ i,j\in S_\theta(U))
 &=
 \mu(\theta)
 \min\left\{
 \frac{r_{i\theta}}{\mu(\theta)},
 \frac{r_{j\theta}}{\mu(\theta)}
 \right\}\\
 &=
 \min\{r_{i\theta},r_{j\theta}\}
 =
 \widehat b_{ij,\theta}.
\end{align*}
Thus the threshold coupling realises both the node-adoption and saturated
edge-co-adoption masses.

\paragraph{Reconstructing recommendation orders.}
For every edge with

\noindent $w_{ij}(\theta)\widehat b_{ij,\theta}>0$, define
\[
 \lambda_{ij,\theta}^{i}
 :=
 \frac{\widehat h_{ij,\theta}^{i}}
      {w_{ij}(\theta)\widehat b_{ij,\theta}},
 \qquad
 \lambda_{ij,\theta}^{j}:=1-\lambda_{ij,\theta}^{i}.
\]
Nonnegativity and the edge-support equality imply that both fractions lie in
$[0,1]$. Whenever a realised terminal set contains both $i$ and $j$, allocate
fractions $\lambda_{ij,\theta}^{i}$ and $\lambda_{ij,\theta}^{j}$ of the
edge's weight to its endpoints. Aggregated over the threshold coupling, edge
$\{i,j\}$ contributes $\widehat h_{ij,\theta}^{i}$ to $i$ and
$\widehat h_{ij,\theta}^{j}$ to $j$.

For each realised set, this fractional allocation defines a node-support
vector. Lemma~\ref{lem:order-compression} replaces it with a distribution over
genuine recommendation orders having the same expected vector. Aggregating over sets
and states preserves each agent's total predecessor support and therefore
its adoption constraint. The reconstructed policy also preserves
$r_{i\theta}$ and $\widehat b_{ij,\theta}$, so its non-adoption constraints
coincide with those verified above. It is feasible for (H--LP) and preserves
every node-additive objective.

\paragraph{Formulation size.}
For each state, (G--LP) has one $r$ variable per node, one $b$ variable per
edge, and two $h$ variables per edge, giving
\[
 |\Theta|\bigl(|V|+3|E|\bigr)
\]
variables. Its node, edge-consistency, edge-support, and obedience constraints
are also $O\!\left(|\Theta|(|V|+|E|)\right)$. This proves the size bound.
\end{proof}

\subsection{Nested policies and explicit representation size}
\label{app:nested-representation}

Fix $\theta$ and arrange the distinct thresholds
$r_{i\theta}/\mu(\theta)$ from largest to smallest. The set
$S_\theta(U)$ in~\eqref{eq:supp-threshold-coupling} changes only when $U$
crosses one of these thresholds. It therefore takes at most $n+1$ distinct
values, and these values form an inclusion chain, proving
Corollary~\ref{cor:nested-optimal-policies}.

For any realised adopter set $S$, the corresponding support vector lies in
$\mathbb R^{|S|}$. By Carath\'eodory's theorem~\cite{Barvinok2002}, it can be
expressed as a convex combination of at most $|S|+1$ vertices of the
graphical zonotope. Each vertex corresponds to an acyclic orientation and
hence to a recommendation order. Therefore, an optimal policy can be represented
using at most
\[
 \sum_{\theta\in\Theta}
 \sum_{S\text{ in the chain for }\theta}
 (|S|+1)
 =
 O(|\Theta|n^2)
\]
state--set--order combinations. Thus the polynomial-size linear programme
also yields a polynomial-size explicit representation of an optimal policy.

\section{Disclosure of AI-Assisted Technologies}
\label{sec:ai-disclosure}

The authors used OpenAI Codex as an assistive tool during the
development of this work. Its use included language and LaTeX editing,
clarifying and checking mathematical arguments, and generating and debugging Python code. The authors independently checked the theorem statements and proofs, executed and validated all experiments, inspected the generated figures and numerical results, and take full responsibility for the paper's content. The interaction involved an extended multi-turn conversation rather than a single prompt.

\end{document}